\documentclass[11pt]{article}

\usepackage[margin=1in]{geometry}
\usepackage{graphicx}
\usepackage{booktabs}
\usepackage{multirow}
\usepackage{amsmath}
\usepackage{amssymb}
\usepackage{siunitx}
\usepackage{microtype}
\usepackage{xcolor}
\usepackage[hidelinks]{hyperref}
\usepackage{caption}
\usepackage{enumitem}
\usepackage[numbers,sort&compress]{natbib}
\usepackage{tikz}
\usetikzlibrary{positioning, arrows.meta, fit, backgrounds}

\newcommand{\code}[1]{\texttt{\small #1}}
\graphicspath{{figs/}}
\title{A Reproducible, Cross-Platform Study of Order-Book Data\\
Structures in a Low-Latency Matching Engine}

\author{%
    Devavarapu Yashwanth$^{1}$ \qquad Ireddi Rakshitha$^{2}$ \qquad Ashritha Gonuguntla$^{3}$ \\[3pt]
    \small $^{1}$ Barclays \qquad $^{2}$ Amazon \qquad $^{3}$ Carnegie Mellon University \\[4pt]
    \small GitHub Repository: \href{https://github.com/Rakshitha-Ireddi/Lob-matching-engine}{github.com/Rakshitha-Ireddi/Lob-matching-engine}
}

\begin{document}
\maketitle
\begin{abstract}
The limit order book (LOB) is the core data structure of every electronic
exchange, and ``how to build a fast one'' is a well-trodden topic.  Yet almost
every published comparison reports a single throughput number, on a single
machine, for a single workload, and is not reproducible.  We present an open,
reproducible study.  A single price--time-priority matching engine is
templated over its book data structure so that the \emph{identical} matching
logic -- verified by a differential test to emit byte-identical event streams
-- runs against three implementations: a dense price array indexed by a
two-level occupancy bitset, an \code{std::map}, and a price-sorted
\code{std::vector}.  A deterministic synthetic order-flow generator provides
the workload; per-command latency is measured with an overhead-corrected
timestamp counter and summarised with a high-dynamic-range histogram; the
whole suite is re-run in continuous integration with a cache simulator.

The headline result is a caution about single-machine benchmarks.  On a
Windows host the bitset book is \SIrange{10}{50}{\percent} faster than
\code{std::map}; on a Linux/glibc host the ranking \emph{inverts} and
\code{std::map} is level or faster.  This is mostly an allocator contest -- a
tree node is allocated and freed per price level: swapping in a pooled node
allocator recovers \SIrange{20}{100}{\percent} of the Windows gap (all of it on
a wide book), and a cache simulator puts the residual data-cache miss-rate
difference at \SI{1.8}{\percent} vs.\ \SI{2.2}{\percent}.  Two findings hold on
both hosts:
the sorted vector's $O(L)$ level insert/erase makes it \SIrange{1.5}{6}{\times}
slower on a deep book with tail latency in the tens of microseconds, and the
bitset book's cost -- and especially its tail -- is flat across book width
and order-flow churn where the baselines are not.  Against a third-party
open-source engine (OCI liquibook), fed the identical stream and verified to
produce identical trades, our engine is \SIrange{1.6}{2.4}{\times} faster with
a \SIrange{3}{5}{\times} tighter tail on the Windows host.  All code, data,
scripts and CI configuration are public.
\end{abstract}

\section{Introduction}

An electronic exchange matches buy and sell orders by \emph{price--time
priority}: an incoming order trades against the best-priced resting orders
first, and against equally-priced orders in arrival order.  The data structure
that holds the resting orders -- the \emph{limit order book} -- is on the
critical path of every order, and its design is a recurring subject of
practitioner writing~\citep{selph2011fastlob,quantcup2014} and, less often,
of academic attention.  The economic stakes of the surrounding latency are
large~\citep{budish2015hft}.

\paragraph{Why the tail, not the mean.}
A matching engine is a single serialisation point: price--time priority is only
well-defined against one totally-ordered command stream, so every participant's
order queues behind the same core.  That makes the \emph{distribution} of
per-command service time, not its average, the quantity that matters.  A
p99.9 that is ten times the median is not a rare inconvenience; at a few million
commands per second it is thousands of orders per second that clear late
relative to their neighbours, which is a fairness question for the venue, a
stale-quote risk for a market maker, and -- in a co-located latency race -- the
difference between capturing and missing a price move~\citep{budish2015hft}.
A benchmark that reports only ``$N$ million orders per second'' discards exactly
the information an exchange operator needs.  Throughout this paper we treat the
p99.9 as the primary figure of merit and the mean as secondary.

Despite the attention, the literature on \emph{implementation} is thin and
hard to build on.  A typical claim is ``$N$ million orders per second'' with
no released code, no description of the order flow, no latency distribution,
and no way to tell how much of $N$ is the book and how much is the harness.
The interesting engineering question -- \emph{how does the choice of book
structure interact with the shape of the book and the mix of order flow, and
how portable is the answer?} -- is essentially unaddressed in a form a reader
can re-run.

This paper is an attempt to fix that for one design space.  Our contributions:

\begin{enumerate}[leftmargin=1.4em]
\item \textbf{A book-agnostic matching engine.}  \code{BasicMatchingEngine<Book>}
  is a single, complete price--time-priority matcher (limit, market,
  immediate-or-cancel, fill-or-kill, post-only, cancel, priority-correct
  modify, self-trade prevention) templated on the book type, so the book is
  the \emph{only} variable between measurements
  (\S\ref{sec:engine}).

\item \textbf{A differential correctness harness.}  A test replays a
  \num{400000}-command stream through all three books across four seeds and
  asserts that the emitted event streams and final books are byte-identical
  (\S\ref{sec:method}).  A second check does the same across the API boundary
  to a third-party engine.

\item \textbf{A reproducible measurement methodology}: a deterministic
  \code{xoshiro256**}~\citep{xoshiro} order-flow generator with tunable book
  width and churn; per-command latency via \code{rdtsc} with the probe cost
  measured and subtracted; a from-scratch HdrHistogram~\citep{hdrhistogram};
  and a GitHub Actions workflow that re-runs everything on a Linux host and
  adds a \code{cachegrind}~\citep{nethercote2007valgrind} pass
  (\S\ref{sec:method}).

\item \textbf{A cross-platform result} (\S\ref{sec:results}).  The
  \code{std::map} vs.\ bitset ranking depends on the system allocator and
  \emph{flips} between the two hosts we measured; the sorted-vector cliff and
  the bitset's tail stability do not.  Against OCI liquibook the engine is
  \SIrange{1.6}{2.4}{\times} faster with a tighter tail.
\end{enumerate}

We make no claim of a novel algorithm.  Every technique used -- a dense
price array with a hierarchical bitset~\citep{selph2011fastlob}, a
single-writer core fed by single-producer/single-consumer
queues~\citep{thompson2011disruptor}, HdrHistogram~\citep{hdrhistogram} --
is prior art.  The contribution is a rigorous, portable, and re-runnable
comparison of a small set of them.

\section{Background and related work}
\label{sec:related}

\paragraph{Order-book dynamics and order-flow models.}
The statistical properties of order flow have been studied extensively.
Zero-intelligence models~\citep{smith2003statistical,farmer2005predictive}
place and cancel orders by simple stochastic rules and reproduce much of the
observed book shape and price diffusion; \citet{cont2010stochastic} give a
tractable birth--death model of the book.  \citet{gould2013limit} survey the
area.  Our generator (\S\ref{sec:method}) is a zero-intelligence model in this
tradition: it is not a replay of a real venue, but it exposes the two levers
-- book width and cancel rate -- that this study needs, and it is
deterministic so that runs are comparable.

\paragraph{Fast LOB implementations.}
The widely-cited practitioner design~\citep{selph2011fastlob} is a dense array
of price levels with $O(1)$ level access and a cached best price; the 2014
QuantCup matching-engine challenge~\citep{quantcup2014} produced several
public entries in a similar spirit, among them a dense-array
\code{C++} book~\citep{tulloch2014quantcuporderbook}.  Production systems are not documented in
the open, but the general shape -- integer (fixed-point) prices, a
level-indexed array, an intrusive per-level FIFO, no allocation on the hot
path -- is folklore.  We implement that (the ``bitset'' book) and, as
baselines, the two textbook alternatives an engineer reaches for first:
one ordered \code{std::map} per side, and a price-sorted \code{std::vector}
per side (the memory layout of \code{boost::flat\_map}).

\paragraph{Why these three structures.}
The design space for a per-side book is large -- balanced trees, skip lists,
B-trees, radix and van Emde Boas trees over the price domain, hash tables of
levels, and the dense array.  We deliberately pick the three an engineer
actually reaches for first: the folklore dense array with a bitscan top of
book, the ordered \code{std::map} that a standard library hands you for free,
and the price-sorted \code{std::vector} that trades $O(\log L)$ pointer chasing
for a contiguous, cache-friendly layout (the memory model of
\code{boost::flat\_map} and \code{absl::btree\_map} at small $L$).  These three
bracket the practical trade-off -- $O(1)$ with a fixed band tax, $O(\log L)$
with per-level node allocation, and $O(\log L)$ search with $O(L)$ mutation --
and the third-party engine we compare against (\S\ref{sec:related}, liquibook)
adds a fourth point: a \emph{per-order} tree.  We return in
\S\ref{sec:discussion} to where the structures we did not implement would land
given what the measurements show.

\paragraph{Concurrency.}
The LMAX Disruptor~\citep{thompson2011disruptor} established the pattern we
use for the surrounding pipeline: a single writer to the shared state, other
stages reached only through bounded lock-free ring buffers.  The matching core
itself is single-threaded by design -- price--time priority is only
well-defined against one totally-ordered command stream.

\paragraph{Measurement.}
HdrHistogram~\citep{hdrhistogram} is the standard tool for latency
distributions with bounded relative error; we reimplement its sub-bucket
scheme.  \code{cachegrind}~\citep{nethercote2007valgrind} provides a
deterministic, CPU-independent cache model, which is what we fall back to
because commodity CI runners do not expose hardware performance counters
(\S\ref{sec:method}).  The importance of allocation and memory-hierarchy
behaviour for data-structure performance is a long-standing
theme~\citep{drepper2007memory}; this study is another data point for it.

\paragraph{Allocators.}
The cost of a general-purpose \code{malloc} on a workload that allocates and
frees small, same-sized objects at high frequency -- exactly what a node-based
container does -- has driven a line of scalable allocator
designs~\citep{berger2000hoard,evans2006jemalloc}.  The behaviours differ
sharply: glibc's \code{malloc} keeps per-thread arenas and size-segregated fast
bins that make a churn of same-sized nodes nearly free, whereas a
general-purpose heap without those structures pays a real cost per node.  This
is why the standard advice for a node-based container on the hot path is to
give it a pooled or arena allocator, and it is the mechanism behind the
platform flip we report in \S\ref{sec:results}.  Our pooled-allocator
experiment (\S\ref{sec:method}) is a controlled test of that mechanism rather
than a new allocator.

\paragraph{Queueing.}
The gap between the peak rate a server can process and the rate at which its
response time stays bounded is the classical utilisation--latency
trade-off~\citep{kleinrock1975queueing}.  We use it in \S\ref{sec:results-load}
to interpret the measured ``load knee'' of the matching core.

\section{The matching engine}
\label{sec:engine}

The engine is \SI{5000}{lines} of C++20.  Only the parts relevant to the study
are described here; the repository has the rest.

\paragraph{Prices are integers.}
A price is a signed 64-bit count of ticks.  Floating point is never used for a
price: \code{0.1} is not representable, so \code{a == b} and \code{a + tick}
would be unsafe, and the level array could not be indexed exactly.  A market
order is modelled as a limit at a sentinel price that always crosses.

\paragraph{The book interface.}
Every book implementation exposes the same small surface -- \code{add},
\code{remove}, \code{reduce\_in\_place}, \code{best\_level(side)},
\code{best\_bid/ask}, \code{marketable\_qty}, \code{snapshot} -- over a shared
\code{PriceLevel} type (an intrusive doubly-linked FIFO of orders plus cached
aggregate quantity and count).  \code{BasicMatchingEngine<Book>} owns a
\code{Book}, an object pool of orders, and an open-addressing
\code{OrderId $\to$ Order*} index, and implements the matching loop once.

\paragraph{The three books.}
\begin{itemize}[leftmargin=1.4em]
\item \textbf{bitset.}  Each side is a \code{std::vector<PriceLevel>} indexed
  by \code{price - min\_price}, so a lookup for a known price is one load.
  Occupancy is a two-level bitset: one bit per level, and a summary word with
  one bit per 64-level word.  \code{best\_bid} scans the summary from the top
  for the highest set bit, then the winning word, with
  \code{std::countl\_zero}; \code{best\_ask} scans from the bottom.  Level
  insert/erase is a bit set/clear.  Memory is
  $\text{band} \times (\text{sizeof(PriceLevel)} + \approx 2\ \text{bits})
  \times 2$, allocated once ($\approx\SI{19}{MB}$ for a \num{200000}-tick
  band).
\item \textbf{\code{std::map}.}  One \code{std::map<Price, PriceLevel>} per
  side, bids with \code{std::greater} so \code{begin()} is the best bid.
  Level lookup, insert and erase are $O(\log L)$; best price is
  \code{begin()}, $O(1)$.
\item \textbf{sorted vector.}  One price-sorted \code{std::vector} per side,
  bids descending so \code{front()} is the best bid.  Lookup is a binary
  search, $O(\log L)$; best price is \code{front()}, $O(1)$; level insert and
  erase are an $O(L)$ \code{memmove}.
\end{itemize}
$L$ denotes the number of occupied price levels.

\paragraph{Pipeline.}
For completeness: the deployable server runs the matcher as one thread,
fed by a TCP order-entry gateway (\code{epoll}/\code{WSAPoll}) and feeding a
UDP multicast market-data publisher, all wired by wait-free SPSC ring
buffers~\citep{thompson2011disruptor}.  The study in this paper uses only the
in-process matching core.

\section{Methodology}
\label{sec:method}

Figure~\ref{fig:method} is the measurement pipeline.  One deterministic command
stream drives the engine, and the \code{Book} template parameter is the only
thing that changes between runs.  Three measurements are taken from the same
run: a hash of the event stream (the differential correctness check), an
overhead-corrected \code{rdtsc} sample per command (fed to a histogram), and a
hash of the trade stream (checked against liquibook).  A latency number and a
correctness proof therefore come from the same execution.  A GitHub Actions
workflow re-runs the whole thing on a Linux host and adds a \code{cachegrind}
pass.

\begin{figure}[t]
\centering
\resizebox{\linewidth}{!}{%
\begin{tikzpicture}[
  font=\footnotesize, >=Stealth, node distance=5mm and 9mm,
  box/.style   ={draw, rounded corners, align=center, inner sep=3.5pt, minimum height=8mm},
  sut/.style   ={box, fill=black!5},
  meas/.style  ={box, fill=blue!6},
  res/.style   ={box, fill=green!7},
  lbl/.style   ={midway, font=\scriptsize, inner sep=1pt}]

\node[box] (gen) {\code{xoshiro256**}\\order-flow generator};
\node[sut, right=of gen] (eng) {\code{BasicMatchingEngine}\\\code{<Book>}\\[1pt]price--time priority};
\node[box, below=4mm of eng, text width=48mm]
  (books) {\code{Book} $\in$ \{\,bitset, \code{std::map},\\ \code{std::map}+pool, sorted vector\,\}};

\node[meas, right=11mm of eng, yshift=13mm]  (hist)   {\code{rdtsc} $-$ probe cost\\$\to$ HdrHistogram};
\node[meas, right=11mm of eng]               (equiv)  {event-stream hash};
\node[meas, right=11mm of eng, yshift=-13mm] (parity) {trade-stream hash};

\node[res, right=10mm of hist]   (knee)  {percentiles,\\load knee,\\throughput};
\node[res, right=10mm of equiv]  (eq)    {all four books\\byte-identical};
\node[res, right=10mm of parity] (lb)    {parity vs.\\OCI liquibook};

\draw[->] (gen) -- node[lbl, above]{\code{Command}} (eng);
\draw[->] (books) -- (eng);
\draw[->] (eng.east) to[out=25,in=180]  (hist.west);
\draw[->] (eng.east) --                  (equiv.west);
\draw[->] (eng.east) to[out=-25,in=180] (parity.west);
\draw[->] (hist)   -- (knee);
\draw[->] (equiv)  -- (eq);
\draw[->] (parity) -- (lb);

\begin{scope}[on background layer]
\node[draw, dashed, rounded corners, fit=(gen)(books)(knee)(lb),
      inner sep=6mm,
      label={[font=\scriptsize, anchor=north]below:%
        GitHub Actions \emph{order-book study}: re-run on Linux (GCC 13) $+$ \code{cachegrind}}]
      {};
\end{scope}
\end{tikzpicture}%
}
\caption{The measurement pipeline.  The book data structure is the only
variable; latency, a correctness proof and a third-party parity check are all
taken from the same run; CI reproduces it on a second host with a cache
simulator.}
\label{fig:method}
\end{figure}

\paragraph{Workload.}
A \code{xoshiro256**} generator~\citep{xoshiro} emits a stream of
\textsc{new}/\textsc{cancel}/\textsc{modify} commands.  New limit prices are
scattered around a mid price that performs a bounded random walk; the scatter
width (\code{--depth-ticks} $D$) sets $L$.  The default mix is
\SI{55}{\percent} new (of which \SI{28}{\percent} cross the spread and
\SI{4}{\percent} are market orders), \SI{35}{\percent} cancels,
\SI{10}{\percent} modifies; a ``churn'' configuration uses \SI{50}{\percent}
cancels.  The generator is standalone-deterministic, so the same seed yields
the same command sequence and -- given a correct engine -- the same trades.
We use \code{xoshiro256**} for its speed and statistical quality, not for any
cryptographic property; it is unsuitable where unpredictability matters, and a
constrained or adversarial setting would need the different generator
selection criteria surveyed in~\citet{kietzmann2021prng}.

\paragraph{Differential correctness.}
\code{tests/test\_book\_equivalence.cpp} replays \num{400000} commands through
\code{BasicMatchingEngine<Book>} for all three \code{Book} types -- plus the
pooled-allocator \code{std::map} variant -- over four seeds, and asserts that a
running hash of every emitted event
(\{type, order id, contra id, price, quantity, leaves\}) and the final
best bid/ask/spread/resting-count are \emph{identical}.  All pass.  For
the third-party comparison (\S\ref{sec:results-lb}) the engines are compared
across an API boundary, so the check is weaker: a hash of the trade stream
(\{price, quantity, aggressor side\}); it also passes byte-for-byte.

\paragraph{Latency.}
\code{lob\_bench --mode core} times from immediately before
\code{engine.process(cmd)} to immediately after -- command in, every
resulting event out.  The delta is taken with \code{lfence;rdtsc}
(\SIrange{6}{13}{ns}), calibrated once against \code{CLOCK\_MONOTONIC}; the
probe cost is measured (back-to-back \code{rdtsc}, minimum of \num{200000}
trials) and subtracted from every sample.  The first \num{1000000} commands
are a warm-up and are not recorded.  Percentiles come from a from-scratch
HdrHistogram (log-linear sub-buckets, three significant figures); a percentile
is reported as the upper bound of its bucket, so latency is never
under-reported.  Throughput is wall-clock time over the batch, with flow
generation excluded from the timed region.

\paragraph{A book-only microbenchmark.}
\code{lob\_bench --mode book} replays the same stream applying \emph{only} the
book operations -- \code{add}, \code{remove}, \code{best\_bid/ask},
\code{snapshot} -- with no matching and no events, to isolate the data
structure for the cache tool.

\paragraph{Open-loop response time.}
\code{lob\_bench --mode core} is \emph{closed-loop}: it never issues the next
command until the current one returns, so it measures service time and cannot
observe queueing.  \code{lob\_bench --mode load} issues commands on a
wall-clock schedule (uniform or Poisson inter-arrival) at a target rate, and
measures each command's response time \emph{from its scheduled arrival} -- so
a backlog appears as growing response time.  This is the
coordinated-omission-free measurement.

\paragraph{Testing the allocator hypothesis.}
\code{lob\_bench --compare --with-pooled-map} adds a fourth book: \code{std::map}
with a free-list node allocator (\code{lob::NodePoolAllocator}) in place of
\code{std::allocator}.  It is byte-identical to plain \code{std::map} by the
differential test.  If the Windows \code{std::map} penalty is allocation, this
should recover most of it.

\paragraph{Hosts.}
The primary host is a passively-cooled Intel Core i3-1125G4 (4c/8t,
\SI{2.0}{GHz} base, \SI{15}{W}) running Windows 11, GCC 16.2,
\code{-O3 -march=native}.  It thermally throttles; throughput drifts
\SIrange{1.8}{3.9}{M\per\second} across a session, so only \emph{within-run}
ratios (all books run back-to-back in one process) are load-bearing.  The
secondary host is a GitHub-hosted Ubuntu runner (AMD EPYC 7763, GCC 13.3, glibc
\code{malloc}), which additionally runs \code{cachegrind}.  Its \code{rdtsc} is
VM-virtualised and coarse and its far tail carries a
$\approx\SI{10}{\micro\second}$ hypervisor-preemption spike common to all books,
so on that host we read throughput and within-run ratios, not absolute latency.
\code{perf} hardware counters were unavailable (\code{perf\_event\_paranoid}
locked down on the runner), which is why the memory-hierarchy evidence in
\S\ref{sec:results} comes from a cache \emph{simulator} rather than the PMU.

\section{Results}
\label{sec:results}

\subsection{Matching core, headline}

On the primary host, \num{50000000} commands, the default workload, one pinned
core: the matching core sustains \SI{3.2}{M} commands\,/\,s
(\SI{215}{ns} median, \SI{809}{ns} p99, \SI{3.6}{\micro\second} p99.9,
\SI{15}{\micro\second} p99.99).  A well-rested run reaches
\SI{3.65}{M\per\second} / \SI{175}{ns} p50; sustained back-to-back runs settle
near \SI{2.5}{M\per\second} / \SI{300}{ns} p50 as the package heats.  The far
tail (one \SIrange{1}{70}{\milli\second} outlier per run) is the OS preempting
the benchmark thread on a non-isolated machine and is reported as measured.

\subsection{Sustainable throughput}
\label{sec:results-load}

\begin{figure}[t]
  \centering
  \includegraphics[width=\linewidth]{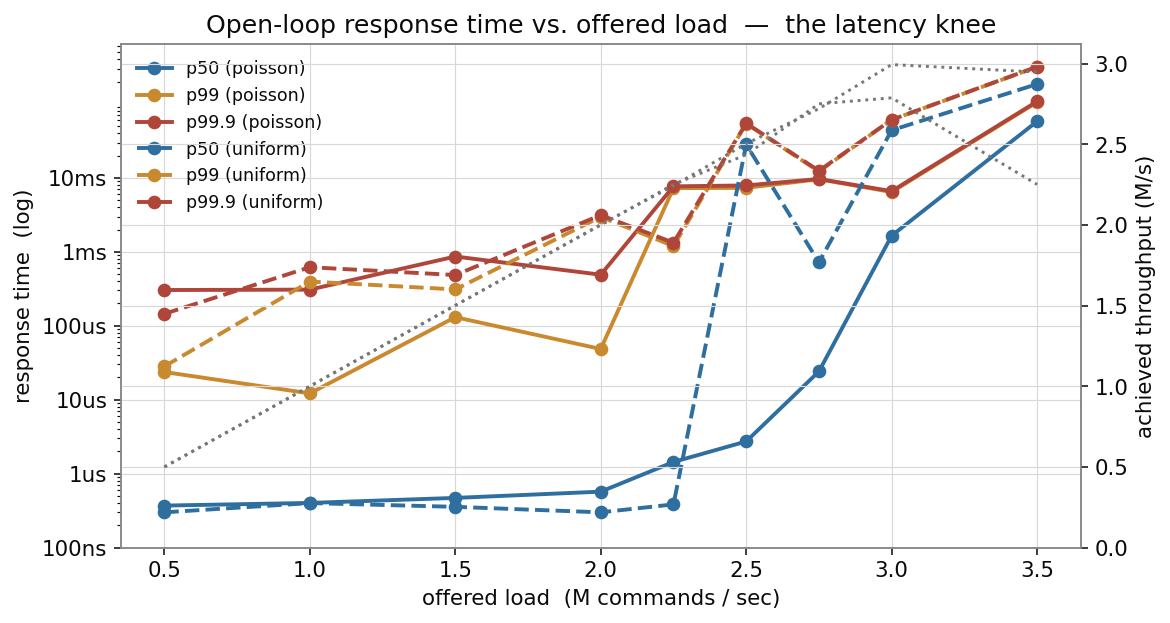}
  \caption{Open-loop response time vs.\ offered load, primary host,
  \code{--depth-ticks 48}.  Solid = Poisson arrivals, dashed = uniform.  Dotted
  grey (right axis) is achieved throughput.  The p50 stays sub-microsecond to
  $\approx\SI{2.2}{M\per\second}$ then goes vertical.}
  \label{fig:load}
\end{figure}

Peak service rate (closed-loop) is one number; the rate at which
\emph{response time} stays bounded is another, and it is the one to provision
for.  \code{--mode load} sweeps the offered rate (Figure~\ref{fig:load}).

The p50 response time is flat at \SIrange{0.3}{0.6}{\micro\second} up to about
\SI{2.2}{M\per\second} offered, then rises through milliseconds as the offered
rate approaches the service ceiling ($\approx\SI{2.8}{}$--\SI{3.3}{M\per\second}
here).  Provisionable throughput is therefore $\approx\SI{2}{M\per\second}$, or
$\approx\SI{70}{\percent}$ of the service ceiling -- the standard
utilisation-vs-latency trade-off.  (The p99/p99.9 at low load are the same
OS-preemption outliers as the closed-loop tail.)

This is the shape an $M/M/1$ queue
predicts~\citep{kleinrock1975queueing}: with mean service rate $\mu$ and
Poisson arrivals at rate $\lambda$, the mean response time is
$1/(\mu-\lambda)$, which is near-flat while $\rho=\lambda/\mu$ is small and
diverges as $\rho\to1$.  The service time here is not exponential -- it is
tight, with a low coefficient of variation and a thin OS-preemption tail -- so
the knee is sharper than textbook $M/M/1$ and sits a little higher, near
$\rho\approx0.75$.  The practical reading is unchanged: the second
\SI{30}{\percent} of the service ceiling is not usable capacity, it is
headroom that keeps the tail bounded, and an exchange that provisions to the
closed-loop peak is provisioning to fall over.  The uniform-arrival curve
(dashed) knees later than Poisson, as expected -- burst-free arrivals need less
headroom -- but real order flow is bursty, so Poisson is the design case.

\subsection{Book structure vs.\ book width -- and the platform flip}
\label{sec:results-flip}

\begin{figure}[t]
  \centering
  \includegraphics[width=\linewidth]{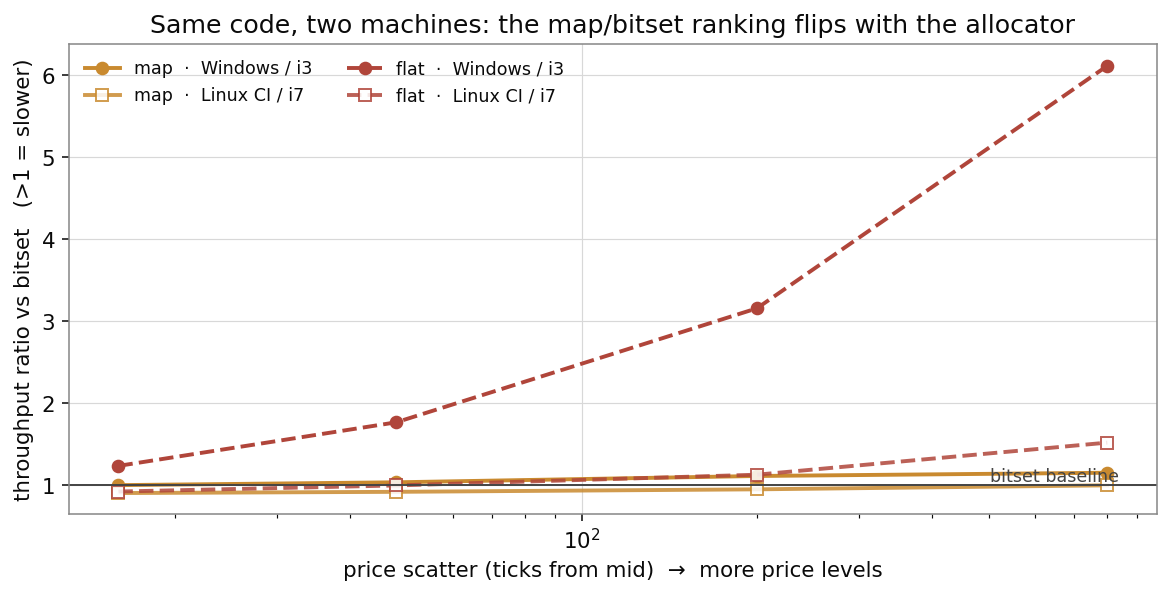}
  \caption{Throughput relative to the bitset book (${>}1$ = slower) as the
  order flow scatters over more price levels, on two hosts.  The
  \code{map}/bitset ranking inverts between Windows and Linux; the sorted
  vector is slower than the bitset on a deep book on both, but far more so on
  Windows.}
  \label{fig:platforms}
\end{figure}

Figure~\ref{fig:platforms} is the headline of the study.  It plots, for
\code{map} and \code{flat}, the throughput ratio to the bitset book as book
width grows, on both hosts.

Table~\ref{tab:win} gives the primary-host numbers.  \code{std::map} is within
\SI{4}{\percent} of the bitset on a shallow book and \SIrange{10}{15}{\percent}
behind as the book widens; under the churn workload it is \SI{1.5}{\times}
slower.  The sorted vector is \SI{1.2}{\times} slower on a shallow book,
\SI{3.2}{\times} at $L\approx$ hundreds and \SI{6}{\times} at $L\approx$
thousands, with p99.9 climbing from \SI{8}{\micro\second} to
\SI{44}{\micro\second}.

\begin{table}[t]
\centering
\caption{Primary host (Windows / i3, GCC 16.2), \num{10000000} commands,
pinned.  ``$\times$'' is the throughput ratio to the bitset book.}
\label{tab:win}
\small
\begin{tabular}{r l r r r r}
\toprule
$D$ & book & \si{M\per\second} & p50 & p99.9 & $\times$ \\
\midrule
\multirow{3}{*}{16}
 & bitset & 3.95 & \SI{173}{ns} & \SI{1.99}{\micro\second} & 1.00 \\
 & map    & 3.94 & \SI{179}{ns} & \SI{2.13}{\micro\second} & 1.00 \\
 & flat   & 3.19 & \SI{176}{ns} & \SI{8.28}{\micro\second} & 1.24 \\
\midrule
\multirow{3}{*}{200}
 & bitset & 3.27 & \SI{222}{ns} & \SI{4.01}{\micro\second} & 1.00 \\
 & map    & 2.94 & \SI{267}{ns} & \SI{3.90}{\micro\second} & 1.11 \\
 & flat   & 1.04 & \SI{307}{ns} & \SI{29.2}{\micro\second} & 3.16 \\
\midrule
\multirow{3}{*}{800}
 & bitset & 3.44 & \SI{215}{ns} & \SI{3.26}{\micro\second} & 1.00 \\
 & map    & 2.98 & \SI{258}{ns} & \SI{3.11}{\micro\second} & 1.15 \\
 & flat   & 0.56 & \SI{292}{ns} & \SI{44.4}{\micro\second} & 6.12 \\
\bottomrule
\end{tabular}
\end{table}

On the Linux runner the picture changes (Table~\ref{tab:linux}).  \code{std::map}
is level with or \emph{faster} than the bitset at every width
(0.91--1.00$\times$), and \SI{0.75}{\times} -- much faster -- under churn.  The
sorted vector still degrades on a deep book but reaches only \SI{1.5}{\times},
not \SI{6}{\times}: the same $O(L)$ \code{memmove}, over a server with more
memory bandwidth and larger caches, costs proportionally less.  What is stable
across both hosts is the bitset book's tail.  Its p99.9 sits near
\SI{0.7}{\micro\second} at every depth on Linux and a few microseconds on the
throttling Windows laptop, but it barely moves \emph{with book width} on either;
the sorted vector's p99.9 grows by an order of magnitude with width on both
hosts, and \code{std::map}'s is flat on glibc but \SIrange{2}{4}{\times} noisier
run-to-run on the Windows heap.

\begin{table}[t]
\centering
\caption{Secondary host (GitHub-hosted Ubuntu runner, AMD EPYC 7763, GCC 13.3),
\num{10000000} commands.  Throughput ratio to the bitset book; ${<}1$ = faster
than bitset.  Latency is not tabulated: this runner's \code{rdtsc} is
virtualised and its far tail is dominated by a $\approx\SI{10}{\micro\second}$
hypervisor-preemption spike common to all books.}
\label{tab:linux}
\small
\begin{tabular}{r l r r}
\toprule
$D$ & book & \si{M\per\second} & $\times$ \\
\midrule
\multirow{3}{*}{16}
 & bitset & 4.33 & 1.00 \\
 & map    & 4.78 & 0.91 \\
 & flat   & 4.68 & 0.93 \\
\midrule
\multirow{3}{*}{200}
 & bitset & 4.10 & 1.00 \\
 & map    & 4.31 & 0.95 \\
 & flat   & 3.63 & 1.13 \\
\midrule
\multirow{3}{*}{800}
 & bitset & 4.01 & 1.00 \\
 & map    & 4.01 & 1.00 \\
 & flat   & 2.64 & 1.52 \\
\midrule
churn & bitset & 3.98 & 1.00 \\
 & map & 5.29 & 0.75 \\
\bottomrule
\end{tabular}
\end{table}

\subsection{Why: an allocator contest}

The book-only microbenchmark, with matching stripped out, shows the bitset's
$O(1)$ more clearly: on the Linux runner it is \SI{1.25}{\times} faster per
operation than either baseline at $L\approx$ thousands, versus a few percent in
the full engine (where shared matching work -- walking FIFO queues, emitting
events -- dilutes it).

\code{cachegrind} on the Linux runner, \code{--depth-ticks 200}, gives D1
miss rates of \SI{1.8}{\percent} (bitset), \SI{2.2}{\percent} (map),
\SI{2.0}{\percent} (flat) -- \code{std::map}'s tree-descent misses are real
but small.  The larger effect is elsewhere: \code{std::map} allocates and
frees one node per price \emph{level} created or destroyed.  On the default
workload the book turns over levels constantly.  Windows's default heap makes
that node churn expensive enough that the bitset's bit-flip wins by
\SIrange{10}{50}{\percent}; glibc's \code{malloc}, with per-thread arenas and
fast bins, makes it cheap enough that the tree's $O(\log L)$ wins.  Same C++,
same \code{libstdc++}, opposite ranking.

\begin{figure}[t]
  \centering
  \includegraphics[width=0.92\linewidth]{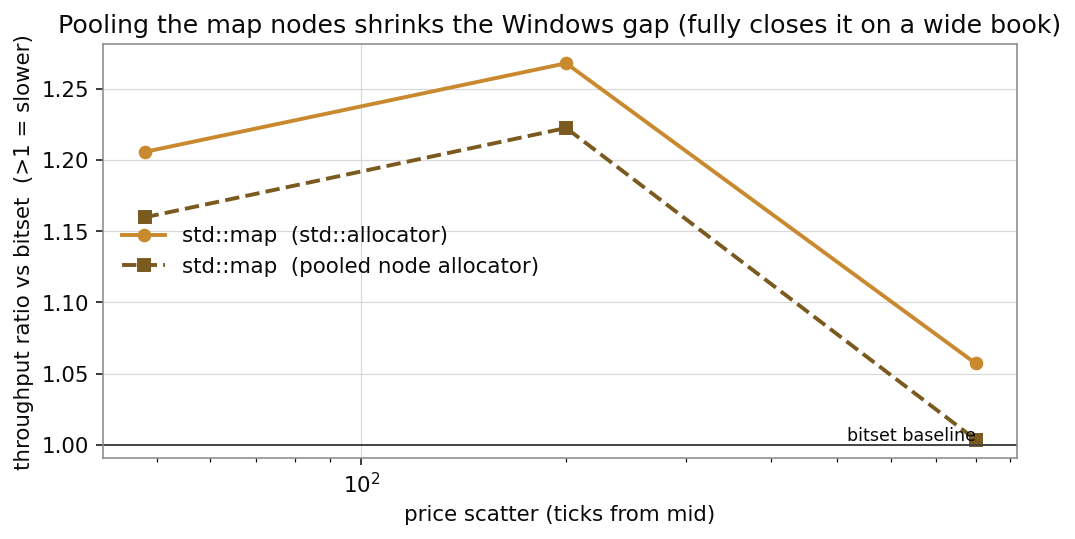}
  \caption{\code{std::map} throughput ratio to the bitset book with the default
  \code{std::allocator} and with a pooled node allocator, primary host.}
  \label{fig:alloc}
\end{figure}

Swapping \code{std::allocator} for a pooled node allocator confirms this
directly (Figure~\ref{fig:alloc}).  On the primary host it takes the
\code{std::map} penalty from $1.21\times$ to $1.16\times$ at \code{--depth-ticks
48}, $1.27\times$ to $1.22\times$ at 200, and \emph{fully to $1.00\times$} at
800 -- i.e.\ 20--100\,\% of the gap is allocation, all of it on a wide book.
Pooling also tightens the tail (p99.9 at depth 200: \SI{3.8}{\micro\second} to
\SI{3.2}{\micro\second}).  The residual $\approx 1.15\times$ at moderate depth
is the genuine $O(\log L)$ tree walk, and it is the size of the cachegrind D1
gap.

The sorted vector is the only structure with a genuinely bad asymptote here:
level insert/erase is an $O(L)$ \code{memmove}.  On a shallow book
($L \lesssim 50$) that is a few cache lines and it is competitive or faster;
on a wide, cancel-heavy book each level change shifts kilobytes and throughput
collapses.

The bitset book's structural cost is portable and real: \code{best\_price}
scans a bitset sized to the configured price \emph{band}, not $L$.  With a
\num{200000}-tick band and a few hundred live levels, that is thousands of
empty words per top-of-book query -- the fixed tax it pays for a cost curve
that is otherwise flat.  A deployment sizes the band to the instrument.

\subsection{Versus a third-party engine}
\label{sec:results-lb}

OCI liquibook~\citep{liquibook} is an established open-source C++ matching
engine.  Its book is a different design point: a \emph{per-order}
\code{std::multimap<ComparablePrice, OrderTracker>} per side -- one tree node
per resting order, not per level.  \code{lob\_bench --engine-compare} feeds
both engines the identical \textsc{new}+\textsc{cancel} stream (market orders
and modifies excluded, as liquibook's replace path is not exercised here) and
hashes the trade stream.  The two engines produce byte-identical trades on
every run.

\begin{figure}[t]
  \centering
  \includegraphics[width=\linewidth]{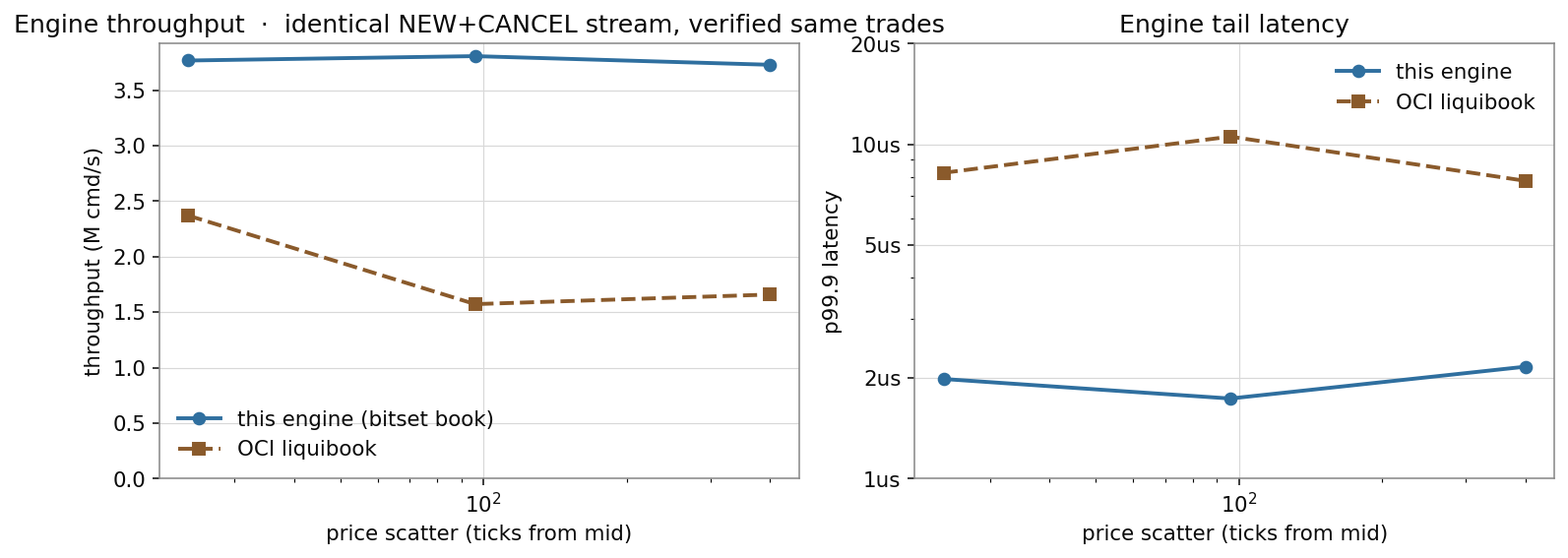}
  \caption{This engine vs.\ OCI liquibook, identical stream, verified
  identical trades.  \num{8000000} events, Windows host, pinned.}
  \label{fig:liquibook}
\end{figure}

On the primary host (Figure~\ref{fig:liquibook}), this engine sustains
\SIrange{3.7}{3.8}{M\per\second} regardless of book depth; liquibook runs at
\SIrange{1.6}{2.4}{M\per\second}, slowing as the resting-order count grows
(its tree has an entry per order, not per level).  This engine is
\SIrange{1.6}{2.4}{\times} faster with a p99.9 of \SIrange{1.7}{2.2}{\micro
\second} against liquibook's \SIrange{7.8}{10.6}{\micro\second}.  The same
allocator caveat applies -- liquibook allocates a node per order, so the
Linux gap (measured in CI) is smaller.

\section{Discussion}
\label{sec:discussion}

\paragraph{The portable advice.}
For a matching engine's book, the data-structure choice should be made on the
\emph{target} platform's allocator and on the tail, not on a throughput
number from a blog.  Concretely: a price-level-indexed array with a bitset
top-of-book is the safe default -- its cost and its tail are flat across book
width, churn, \emph{and} host.  It is rarely the fastest and never close to
the slowest.  \code{std::map} is a fine choice on a platform with a fast
allocator and a book that does not churn violently; it is the one to avoid on
a slow allocator or under heavy level turnover -- though a pooled node
allocator recovers most of that penalty (\S\ref{sec:results-flip}) and is the
first thing to try.  A sorted vector is only ever right for a book that stays
shallow.

\paragraph{A short checklist.}
The study reduces to a few concrete rules for someone building or reviewing a
matching engine's book:
\begin{enumerate}[leftmargin=1.6em, itemsep=1pt]
\item Benchmark on the deployment OS, compiler and allocator.  A ranking taken
  from a different \code{malloc} does not transfer -- ours inverted between two
  mainstream platforms with the same source and standard library.
\item Report the p99.9 and p99.99, not just throughput.  In a serialised
  matching core the tail is what participants experience, and it is the metric
  that most cleanly separated the three structures.
\item Sweep book width and cancel rate, not one workload.  The sorted vector
  looked competitive at $L\lesssim50$ and collapsed by $6\times$ at
  $L\approx$ thousands; a single-depth benchmark would have missed that.
\item If a node-based container is on the hot path, give it a pooled or arena
  allocator before rejecting it -- that alone closed \SIrange{20}{100}{\percent}
  of the \code{std::map} gap here.
\item Size the bitset band to the instrument.  The dense array's only real cost
  is scanning empty words up to the configured band; a band ten times wider
  than the live book is a self-inflicted tax.
\item Keep a differential test.  Swapping the book is only safe because a hash
  of the event stream proves every implementation matches bit-for-bit.
\end{enumerate}

\paragraph{Beyond these three structures.}
The measurements let us place the structures we did not implement.  A
\emph{B-tree} of levels (e.g.\ \code{absl::btree\_map}) keeps \code{std::map}'s
$O(\log L)$ but allocates a fat node per handful of levels instead of one per
level, so it should behave like the pooled \code{std::map} -- most of the
allocator sensitivity gone, the residual $\log L$ walk remaining, and better
cache behaviour on iteration.  A \emph{radix or van Emde Boas tree} over the
tick domain gets $O(1)$-ish level access like the bitset but with allocation
proportional to occupied levels rather than a fixed band, trading the band tax
for pointer chasing and per-level nodes -- attractive only for a very wide,
sparse price domain.  A \emph{hash map of levels} removes the ordering entirely
and needs a separate structure for the best price; it is the per-order
\code{multimap} in liquibook, restructured, and our comparison suggests the
per-entry allocation would dominate on a slow heap.  None of these change the
headline: the allocator and the tail decide it, and the dense array sidesteps
both by allocating once.

\paragraph{How this maps to a production engine.}
The workload here is a single instrument's book driven by a zero-intelligence
flow.  A real venue runs one book per symbol, thousands of them, which changes
the arithmetic in the dense array's favour: the band tax is paid per symbol but
the per-symbol live book is usually shallow, and the array's single up-front
allocation means no heap traffic at all once the venue is warm -- no
fragmentation, no allocator lock, no per-level node touching a cold line.  A
node-based book multiplies its allocator sensitivity by the symbol count.  The
tail behaviour we measured is also the property that compounds worst at scale:
a matching core shared across symbols turns any one book's p99.9 spike into
head-of-line blocking for every other symbol behind it in the command queue.

\paragraph{Threats to validity.}
Two hosts and two compilers is a small sample; the \emph{direction} of the
\code{map}/bitset result should not be trusted beyond ``it is
allocator-sensitive, measure on your target.''  The two hosts also differ in
more than the allocator -- a throttling 15\,W laptop versus a virtualised
server core -- so the flip is consistent with an allocator cause and the
pooled-allocator experiment supports it, but does not isolate it beyond doubt.
The primary host thermally throttles and the CI host has a coarse virtualised
timer, so only within-run ratios are used.  The order flow is a
zero-intelligence model, not a venue replay -- book width and churn are swept,
but a real ITCH replay with its heavy-tailed order sizes, quote-stuffing
bursts and diurnal shape would be a stronger workload and could change the
per-structure margins.  The cache evidence is a simulator, not hardware
counters, because commodity CI blocks the PMU.  The liquibook comparison
excludes market orders and modifies, and holds only across the API boundary
(trade-stream equality, not internal-event equality).  Finally, all books were
compiled by the same compiler on each host; a study across compilers on one
host would separate allocator effects from code-generation effects that this
one folds together.

\paragraph{What bare-metal measurement would add.}
The one experiment this setup cannot run is a hardware-counter breakdown.  On a
self-hosted runner or a bare-metal Linux box with CPU isolation, huge pages and
an unlocked PMU, we would report cycles per command, LLC-miss rate, branch
mispredicts and \code{dTLB} misses per structure, and re-measure the tail with
the OS-preemption source removed rather than reported around.  We expect that
to (i) confirm the cachegrind D1 ordering with real LLC numbers, (ii) shrink
the far tail from tens of microseconds to the low single digits, making the
structural p99.9 differences the dominant tail effect rather than a co-tenant
of OS noise, and (iii) let the open-loop knee be measured at a fixed clock
instead of under thermal drift.  None of that is expected to move the
\emph{direction} of any result; it would tighten every number and let the tail
comparison be made at the resolution the argument deserves.

\paragraph{Reproducibility.}
Everything in this paper is produced by the artifact~\citep{lobrepo}: the
engine, the three books, the generator, \code{lob\_bench}, the differential
tests, the plotting scripts, and a GitHub Actions workflow
(\code{order-book study}) that re-runs the full comparison on Linux with
\code{cachegrind} and publishes the numbers as a build artifact.  The
liquibook dependency is pinned to a specific commit.

\section{Conclusion}

``How to build a fast limit order book'' has a folklore answer -- a
level-indexed array with an $O(1)$ top of book -- and it is a good default.
But the margin over an \code{std::map} is not an algorithmic constant: it is
set by the system allocator, and it inverts between two common platforms.
What is robust is the \emph{tail}: the level-indexed bitset book keeps a
p99.9 of a few microseconds across every book width and order-flow mix we
tried, and beats an established third-party engine by
\SIrange{1.6}{2.4}{\times} on identical, verified-equivalent input.  For a
matching engine, where the tail is the product, that is the property to
select for -- and to measure, reproducibly, on the machine you will deploy
on.

\small
\bibliographystyle{plainnat}
\bibliography{refs}

\end{document}